\documentclass[11pt,a4paper]{article}
\usepackage[T1]{fontenc}
\usepackage{lmodern}
\usepackage[margin=1in]{geometry}
\usepackage{amsmath,amssymb,booktabs,microtype}

\usepackage{graphicx,caption,placeins,xurl}
\usepackage[numbers,sort&compress]{natbib}
\usepackage[hidelinks]{hyperref}
\newcommand{\doi}[1]{\href{https://doi.org/#1}{\nolinkurl{doi.org/#1}}}
\makeatletter
\renewcommand{\@seccntformat}[1]{\csname the#1\endcsname.\enspace}
\makeatother
\newcommand{\pf}{\textit{P.~falciparum}}
\newcommand{\km}{\ensuremath{\mathrm{km}^{2}}}
\newcommand{\paperTitle}{Effects of map coverage on changes in modelled \textit{Plasmodium falciparum} incidence in the Philippines}
\hypersetup{pdftitle={Effects of map coverage on changes in modelled Plasmodium falciparum incidence in the Philippines},pdfauthor={Clarenz B. Magsakay and Ariane Joy Sombrito},pdfkeywords={Malaria, spatial epidemiology, geographic coverage, Palawan, incidence, surveillance}}

\begin{document}
\begin{center}
{\LARGE\bfseries \paperTitle\par}
\vspace{1.1em}
{\large Clarenz B. Magsakay\textsuperscript{1,*} and Ariane Joy Sombrito\textsuperscript{2}\par}
\vspace{0.6em}
{\small
\textsuperscript{1}Department of Mathematics\par
\textsuperscript{2}Department of Medical Laboratory Science\par
Saint Louis University, A. Bonifacio Street, Baguio City 2600, Philippines\par
\textsuperscript{*}Corresponding author, \href{mailto:cbmagsakay@slu.edu.ph}{cbmagsakay@slu.edu.ph}\par}
\end{center}

\begin{abstract}
In the August 2026 release of the Malaria Atlas Project, mean modelled \textit{Plasmodium falciparum} incidence in the Philippines increased by 66.5\% from 2000 to 2024 across the areas mapped in each year. In locations mapped in both years, mean incidence decreased by 51.2\%. Map coverage decreased from 72.1\% to 9.0\% of the study area. In 2000, mean incidence in locations retained in 2024 was 5.2 times that in locations subsequently omitted. A decrease of 70.7\% in the retained locations would have been required to reach the overall mean in 2000. To determine how often the direction of change depended on map coverage, area-weighted means were compared for all 300 year pairs in each of the August 2025 and August 2026 releases. For 62 of the 120 pairs at least ten years apart, both releases showed an increase across the areas mapped in each year and a decrease in matched locations. The releases disagreed on the direction of change for 19 of these pairs before matching and four after matching. When published estimates were temporarily withheld, matching gave the smallest mean absolute error among five methods for ten-year changes in both releases. From 2022 to 2023, both releases showed an increase across 91.4\% of the continuously mapped area in Palawan, where reported malaria cases for all species combined more than doubled. Long-term comparisons should report changes in incidence in matched locations, the proportion of the original area retained and initial incidence in retained and omitted locations.
\end{abstract}


\section{Introduction}

The mean incidence of malaria in an area can decrease substantially and still exceed the earlier mean for a much larger region. If estimates remain available mainly in the areas where incidence was initially high, the mean calculated from all available estimates can increase even as incidence decreases in the locations represented in both years. The direction of the change then depends on which locations are included in the comparison.

This distinction is particularly relevant to the Philippines. In 2015, Palawan accounted for most of the malaria cases reported in the country \citep{who2017}. In 2024, the Global Fund identified Palawan as the only Philippine province with active transmission \citep{fund}. The geographic extent of malaria and the size of the population at risk can change at different rates \citep{hay}. A further distinction arises when incidence is estimated from a map. The area for which estimates are available determines which locations contribute to the mean, irrespective of the population residing in each location.

The Malaria Atlas Project (MAP) provides annual estimates of malaria incidence on a common geographic grid and separate estimates for countries and administrative units. The published methods describe the use of routine surveillance, adjustments for treatment seeking and reporting, and spatial models for estimating the distribution of incidence within administrative units \citep{weiss2019,weiss2025}. Although the grid is fixed, the locations with incidence estimates can differ across years. Successive releases can also provide different estimates for the same location and year.

This study examined how changes in map coverage affected estimates of the direction and magnitude of changes in modelled \textit{Plasmodium falciparum} incidence in the Philippines from 2000 to 2024. The change in mean incidence across all locations mapped in each year was compared with the change in locations mapped in both years. The extent to which the latter change represented a larger area was assessed by temporarily withholding published estimates from earlier maps. Differences between two successive releases were then examined by province, and annual changes in Palawan were compared with changes in reported malaria cases.

\section{Data and methods}

\subsection{Annual incidence estimates and administrative boundaries}

The August 2025 and August 2026 releases of the MAP annual \pf{} incidence grids were obtained through the MAP Web Coverage Service \citep{map25,map26}. The 25 years common to both releases were retained. The origin, dimensions and spacing of the grids were checked before the cells were matched. The native spacing was $1/24$ of a degree, or approximately 5~km. Annual clinical incidence was expressed as a relative change or an index within each release. The first band was read directly, and the value $-9999$ denoting an unavailable estimate was excluded. At five locations examined over 25 years in each release, all 94 positive values returned by the MAP point service agreed with the first band. The remaining 31 returns in each release were zeros in cells without a raster estimate.

The study area comprised the same 81 first-level administrative units in version 4.1 of the Database of Global Administrative Areas (GADM) throughout the study period \citep{gadm}. These units, referred to as provinces for brevity, include Metropolitan Manila and retain the earlier boundaries of Maguindanao and Davao del Sur. Puerto Princesa City is included in the Palawan unit. Grid cells were intersected with the provincial boundaries in an equal-area projection (EPSG 6933). The portion of a cell within each province was assigned to that province. For comparisons across the entire study area, these portions were added before a cell was counted or assigned to a comparison group.

\subsection{Geographic coverage of the incidence maps}

Annual coverage was calculated as the percentage of the land area of each administrative unit with an incidence estimate. Overall coverage was calculated using the combined area of the 81 units. Provinces with estimates covering at least 10\% of their area were counted to distinguish substantial coverage from small overlaps along provincial boundaries. The counts were also obtained at cutoffs of 1\%, 5\%, 20\%, 50\%, 75\%, 90\% and 95\%. The cutoffs were used only in summarising provincial coverage. Every mapped cell with a positive area of intersection was included in the area-weighted comparisons.

An earlier extraction of the August 2025 release at 4,356 fixed locations was used to assess the effect of point sampling on provincial classification. Up to 60 locations per province had been retained from a $0.05^\circ$ grid in order of longitude and then latitude. Positive values, zeros and empty responses were compared with the corresponding raster cells. For each province and year, the number of positive returns was divided by the total number of sampled locations, including those with empty responses. The resulting classification at the 10\% cutoff was compared with the classification based on area.

\subsection{Changes in mean incidence on different geographic areas}

Let $S_t$ denote the set of cells with estimates in year $t$, $x_{it}$ the modelled incidence in cell $i$ and $w_i$ the area of that cell within the study boundary. For a nonempty subset $S$ of $S_t$ with positive area $W(S)=\sum_{i\in S}w_i$, the area-weighted mean was calculated as
\begin{equation}
\mu_t(S)=\frac{\sum_{i\in S}w_i x_{it}}{W(S)}.
\label{eq:mean}
\end{equation}
The weights describe the distribution of incidence over the mapped area. A population-weighted mean would require the number of residents in each cell. Percentage changes within a release are invariant to multiplication of all cell values by the same positive constant.

For initial year $s$ and final year $t$, let $A=S_s$, $B=S_t$ and $R=A\cap B$. The percentage changes across all available locations and across the same locations were calculated, respectively, as
\begin{equation}
d_{\mathrm{all}}=100\left(\frac{\mu_t(B)}{\mu_s(A)}-1\right),
\qquad
d_R=100\left(\frac{\mu_t(R)}{\mu_s(R)}-1\right).
\label{eq:two}
\end{equation}
An estimate in an intervening year was not required for a cell to belong to $R$. A separate annual series was calculated on the intersection of all 25 maps. All areas and initial means used as denominators were positive.

When the final map is a subset of the initial map, $B=R$. Both changes in equation~\eqref{eq:two} then have the same final mean. Dividing the initial mean of the retained cells by that of the entire initial map gives $k=\mu_s(R)/\mu_s(A)$. Substitution yields
\begin{equation}
1+\frac{d_{\mathrm{all}}}{100}=k\left(1+\frac{d_R}{100}\right),
\qquad
d_R^{*}=100\left(\frac{1}{k}-1\right).
\label{eq:threshold}
\end{equation}
At $d_R=d_R^{*}$, the two maps have equal overall means. For $k>1$, a decrease in the retained locations gives an increase across the two mapped areas precisely when $d_R^{*}<d_R<0$. The general decomposition for maps that both gain and lose cells is given in Appendix~\ref{app:decomposition}.

\subsection{Change required in the area omitted from the final map}

A separate calculation was made to determine how much incidence would have to change in the omitted area to offset the observed change in the retained area. For $B=R\subsetneq A$, let $D=A\setminus R$ and let $p$ denote the proportion of the initial area-weighted sum of incidence attributable to $R$. If a comparable final mean could be defined on $D$, let $d_D$ denote its hypothetical percentage change. The percentage change $d_A$ over the full initial area would satisfy
\begin{equation}
p=\frac{W(R)\mu_s(R)}{W(A)\mu_s(A)},\qquad
d_A=p\,d_R+(1-p)d_D,\qquad
d_D^{*}=-\frac{p\,d_R}{1-p}.
\label{eq:omitted}
\end{equation}
The second equality follows by adding the changes in the area-weighted sums on $R$ and $D$ and dividing by the initial sum on $A$. For $0<p<1$, $d_A$ is zero when $d_D=d_D^{*}$ and positive when $d_D>d_D^{*}$. The weight $p$ depends on both the area and the initial mean incidence of the retained locations. It does not represent a proportion of malaria cases. No value was assigned to a location for which the final map provided no estimate.

\subsection{Comparisons across years, provinces and releases}

All $\binom{25}{2}=300$ pairs of years were examined in chronological order in each release. A reversal was recorded when $d_{\mathrm{all}}d_R<0$. Consecutive years and intervals of at least ten years were examined separately. In an exploratory comparison, year pairs with reversals in both releases were identified, and the number of pairs for which the releases differed in direction was calculated before and after matching. The comparison was repeated for pairs for which both absolute percentage changes were at least 10\%. The first and last three years were compared, followed by the first and last five years. Within each window, annual means were averaged using either all cells available each year or only cells mapped in every year of both windows. Sensitivity to boundary assignment was assessed by assigning whole cells according to their centres and weighting by their full projected areas.

The period 2018--2024 was selected after inspection of the annual counts of provinces meeting the coverage cutoff. On the area mapped in all seven years, each province's contribution in percentage points was calculated as its share of the area multiplied by the difference between its final and initial means, divided by the overall initial mean and multiplied by 100. Provincial contributions were compared between releases. The overall change was also calculated from 2019, 2020 and 2022 to 2024. Agreement on the direction of change was measured by summing cell areas for each combination of directions in the two releases and dividing by the common area.

National estimates of annual clinical incidence for all ages were obtained separately from MAP Trends and indexed to the national point estimate in 2000 in each release, set to 100 \citep{map25,map26}. The supplied lower and upper limits were divided by the same reference value and multiplied by 100. These limits pertain to individual annual estimates. Estimating uncertainty in a spatial average or in its change would require the joint distribution of the estimates across cells and years. The comparisons of periods, boundaries and releases assess sensitivity to these choices.

\subsection{Recovery of changes after withholding published estimates}

A retrospective comparison was conducted to assess how well the change in the locations still mapped represented the change in a larger area. The reference for each pair was the percentage change on all cells mapped in both years, calculated before any estimates were withheld. Geographic exclusions observed in later maps were used to select the cells to be withheld, consistent with the use of spatially structured assessment when predictions are required for other locations \citep{roberts,meyer}. All consecutive and ten-year pairs ending by 2023 were considered.

For each reference area $R$, the final estimates were first withheld from cells absent in the map for year $t+1$. In a separate comparison, the final estimates were withheld from cells absent in the 2024 map. In each case, the initial estimates were retained for all cells in $R$. Only the geographic coverage of the later map was used to select the cells. A pair was eligible when both the withheld and remaining areas were positive. The percentage change over $R$ was estimated using five methods.

\begin{enumerate}
\setlength{\itemsep}{2pt}
\item The final mean in the remaining cells was compared with the initial mean over the full reference area.
\item The final mean was compared with the initial mean on the same remaining cells.
\item The initial value of each withheld cell was carried forward to the final year.
\item Final values in the withheld cells were estimated by area-weighted linear regression with an intercept. Negative predictions were set to zero.
\item Final values in the withheld cells were estimated by an area-weighted regression tree with a maximum depth of three and a minimum of 3\% of the total training weight in each terminal node.
\end{enumerate}

The last three methods retained all available final estimates when calculating the mean over $R$. Both regression models were fitted separately for each pair, release and geographic exclusion using only the remaining cells. The initial incidence in a cell was the sole predictor of its final incidence. The tree was fitted with the squared-error criterion in scikit-learn with random seed 20261228 \citep{sklearn}. Model specifications were fixed before the withheld values were scored.

The absolute difference between each estimated change and the reference change was measured in percentage points. The mean and median absolute errors and the number of changes with the opposite sign were calculated, giving equal weight to each year pair. Following the initial analysis of all eligible pairs, the two geographic exclusions were compared over identical pairs. Sensitivity to individual comparisons was assessed by omitting one pair at a time. The years and cells recur across comparisons, and the releases share data and methods. The frequencies and errors are descriptive summaries of these maps.

\subsection{Comparison with reported malaria cases}

Annual changes in Palawan were examined for 2013--2015 and 2022--2024. The periods were selected after inspection of the maps to include the increase in reported cases in 2015 and the most recent three years shared by both releases. A public series of annual, province-wide \pf{} counts covering either period could not be verified. Two comparisons were therefore made. Reports for all malaria species in Palawan provided a geographic comparison, and national \pf{} reports provided a species-specific comparison.

For 2013--2015, the counts for the three districts of Palawan were added \citep[Table~1]{blanco}. The direction of change from 2014 to 2015 was also examined using a separate listing from the Provincial Health Office \citep[slide~14]{espino}. For 2022--2024, the Department of Health counts for Palawan and Puerto Princesa City were added to match the GADM boundary \citep[Table~5.8]{psa}. The published provincial rate excluding the city was examined separately. Changes were calculated only between consecutive years within each source.

National counts were obtained from the long-format worksheets of the \textit{World malaria report 2025} \citep{who25}. The \pf{} category in Annex~4K was retained separately from mixed infections. The confirmed count for all species in Annex~4J was divided by the total number of microscopy and rapid diagnostic test examinations and multiplied by 100. The corresponding number of confirmed cases per 100 examinations was also calculated for each diagnostic method. The national counts were checked against Annexes~3D and 3E of the \textit{World malaria report 2026} \citep{who26}. The long-format worksheets include 2013 and 2014 although the annex titles specify 2015 as the first year.

\section{Results}

\subsection{Geographic distribution of incidence estimates}

\begin{figure}[htbp]
\centering
\includegraphics[width=\linewidth]{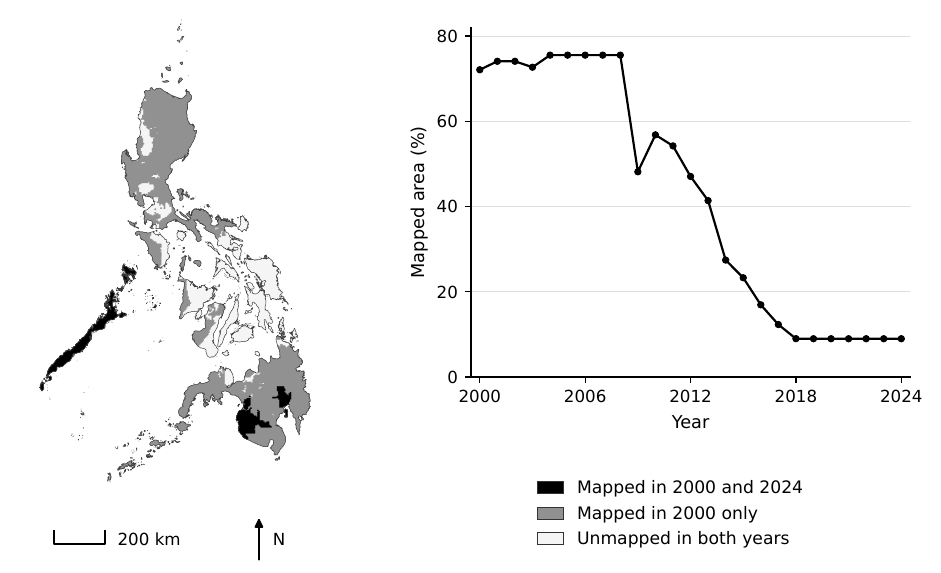}
\caption{Locations mapped in 2000 and 2024 (left) and annual coverage of the study area (right). Adapted from MAP (\href{https://creativecommons.org/licenses/by/3.0/}{CC BY 3.0}) and GADM 4.1. Map lines delineate study areas and do not necessarily depict accepted national boundaries.}
\label{fig:coverage}
\end{figure}

Estimates were available for 213,276 of the 295,857~\km{} in the study area in 2000 and for 26,592~\km{} in 2024. Coverage decreased from 72.1\% to 9.0\% of the study area (Figure~\ref{fig:coverage}). The two releases covered exactly the same cells in each year. All 171,616 cell-year estimates in each release were positive.

The number of provinces with estimates covering at least 10\% of their area decreased from 53 in 2000 to eight in 2017 and four in 2018. From 2018 through 2024, coverage was at least 92.1\% in each of Davao del Norte, Maguindanao, Palawan and Sultan Kudarat and at most 1.7\% in each of the remaining provinces. The same four provinces met every cutoff tested from 5\% to 90\% throughout this period.

Of the 108,900 location-years in the earlier point extraction, 39,581 had a positive value, 69,194 had a zero and 125 had an empty response. Every positive value agreed with its raster estimate. Every zero and empty response occurred in a cell without an estimate. Of 2,025 province-years, 754 met the 10\% cutoff with point sampling and 746 with area weighting. Seven classifications changed in Oriental Mindoro and one in Albay.

\subsection{Changes in incidence from 2000 to 2024}

All 1,564 cells with an estimate in 2024 also had an estimate in 2000. These cells accounted for 12.5\% of the area mapped in 2000. In the August 2026 release, mean incidence in these locations decreased by 51.2\% between 2000 and 2024. Comparing all mapped locations in each year gave an increase of 66.5\% (Table~\ref{tab:threshold}).

In 2000, the retained locations had a mean incidence 5.2 times that of the omitted locations. With the overall mean in 2000 set to 100, the mean for the retained locations decreased from 341.2 to 166.5. A decrease of 70.7\% would have been required for their mean to reach 100. In the August 2025 release, the initial mean in the retained locations was 6.2 times that in the omitted locations. The decrease of 77.47\% exceeded the 73.45\% required to reach the overall initial mean. Both geographic comparisons consequently showed a decrease in the earlier release.

\begin{table}[htbp]
\centering
\caption{Mean incidence indices and percentage changes by geographic coverage, 2000--2024.}
\label{tab:threshold}
\small
\begin{tabular*}{\linewidth}{@{\extracolsep{\fill}}lrr@{}}
\toprule
Quantity & August 2025 & August 2026\\
\midrule
\multicolumn{3}{@{}l}{\textit{Incidence index, all locations mapped in 2000 set to 100}}\\
Retained locations in 2000 & 376.60 & 341.16\\
Omitted locations in 2000 & 60.60 & 65.65\\
Retained locations in 2024 & 84.84 & 166.52\\
\addlinespace
\multicolumn{3}{@{}l}{\textit{Changes calculated from published estimates (\%)}}\\
All locations mapped in each year, $d_{\mathrm{all}}$ & $-15.16$ & $+66.52$\\
Locations mapped in both years, $d_R$ & $-77.47$ & $-51.19$\\
Change in $R$ required for $d_{\mathrm{all}}=0$ & $-73.45$ & $-70.69$\\
\addlinespace
\multicolumn{3}{@{}l}{\textit{Sensitivity to the change in omitted locations (\%)}}\\
Retained share of the initial weighted sum, $100p$ & 46.95 & 42.54\\
Change over the initial area if $d_D=0$ & $-36.38$ & $-21.77$\\
Change in $D$ required for $d_A=0$ & $+68.58$ & $+37.89$\\
\bottomrule
\end{tabular*}
\end{table}

The two releases showed a decrease in 70.7\% of the area mapped at both dates and an increase in 18.2\%. They differed in direction in the remaining 11.1\%. The decrease in mean incidence on common cells persisted when the first and last three or five years were averaged and when whole cells were assigned by their centres (Appendix~\ref{app:windows}).

Although only 12.5\% of the original area remained mapped, it accounted for 42.5\% of the initial area-weighted sum of incidence in the 2026 release. If the mean in the omitted area had remained unchanged, the mean over the entire area mapped in 2000 would have decreased by 21.8\%. An increase of 37.9\% in the omitted area would have offset the decrease in the retained locations. The corresponding increase required in the 2025 release was 68.6\%. Assigning cells by their centres gave estimates of 36.6\% and 67.9\%, respectively.

The national incidence estimates published by MAP decreased by 91.4\% in the 2025 release and 84.2\% in the 2026 release. With the respective national estimates in 2000 set to 100, the 2024 indices were 8.65 and 15.76. The corresponding annual limits were 4.28--17.79 and 0.01--64.05.

\subsection{Frequency and direction of reversals}

\begin{figure}[htbp]
\centering
\includegraphics[width=\linewidth]{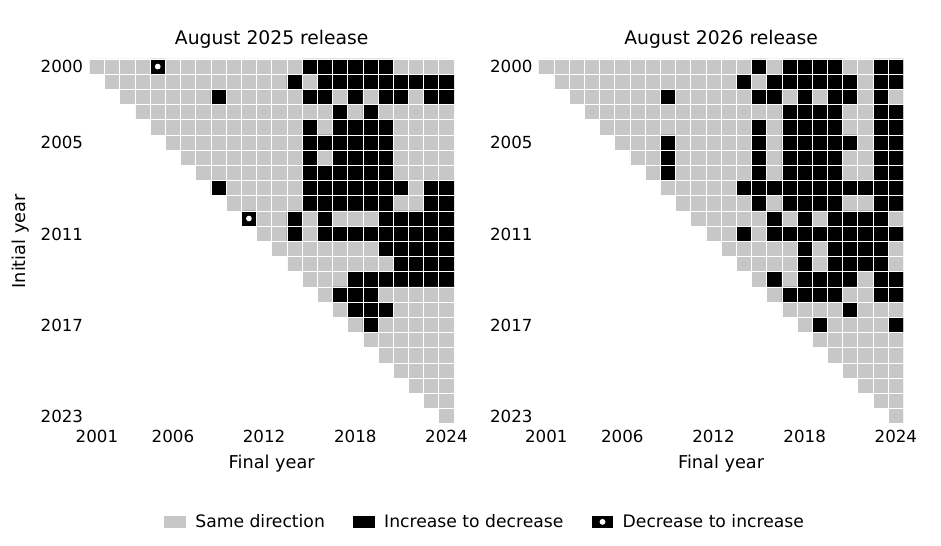}
\caption{Direction of change using all mapped locations and then only those mapped in both years. The direction reversed in 108 of 300 year pairs in the 2025 release and 121 of 300 in the 2026 release.}
\label{fig:reversals}
\end{figure}

The direction of change differed between the two geographic comparisons in 108 of 300 year pairs in the 2025 release and 121 of 300 in the 2026 release (Figure~\ref{fig:reversals}). In 106 of the 108 reversals in the earlier release and all 121 in the later release, mean incidence increased across the areas mapped in each year and decreased in the same locations. Among pairs with an absolute change of at least 10\% in both comparisons, the directions differed in 85 of 251 pairs and 99 of 247 pairs, respectively.

For intervals of at least ten years, the direction differed in 69 of 120 pairs (57.5\%) in the 2025 release and 78 of 120 (65.0\%) in the 2026 release. In 62 of these 120 pairs, both releases showed an increase across the areas mapped in each year and a decrease in matched locations. The releases differed in direction for 19 of the 120 pairs before matching and four after matching. Among the 24 consecutive pairs, the choice of area reversed the direction of change in two pairs in the earlier release and none in the later release. From 2008 to 2009, for instance, mean incidence in the earlier release increased by 24.4\% across the areas mapped in each year and decreased by 2.0\% on the common area.

\subsection{Accuracy of estimated changes after geographic exclusions}

In both releases, the same 12 consecutive and nine ten-year pairs were eligible under both geographic exclusions. In the consecutive pairs, applying the following year's coverage withheld a median of 22.5\% of the reference area. Restricting both means to the same locations decreased the mean absolute error from 27.88 to 1.53 percentage points in the 2025 release and from 27.18 to 2.27 percentage points in the 2026 release (Table~\ref{tab:masks}). Matching recovered the direction of the reference change in all 12 pairs in the earlier release and 11 in the later release.

\begin{table}[htbp]
\centering
\caption{Mean absolute error in the estimated percentage change after withholding final-year estimates, in percentage points.}
\label{tab:masks}
\small
\begin{tabular*}{\linewidth}{@{\extracolsep{\fill}}llrrrrrr@{}}
\toprule
MAP & Coverage & Area & Different & Matched & Carry & Linear & Regression\\
release & applied & withheld (\%) & areas & areas & forward & regression & tree\\
\midrule
\multicolumn{8}{@{}l}{\textit{Consecutive years, 12 pairs}}\\
2025 & Next year & 22.5 & 27.88 & 1.53 & 2.16 & 2.29 & 3.31\\
2026 & Next year & 22.5 & 27.18 & 2.27 & 1.74 & 3.58 & 4.68\\
2025 & 2024 & 79.9 & 221.08 & 18.77 & 12.45 & 34.63 & 26.00\\
2026 & 2024 & 79.9 & 211.31 & 18.76 & 12.95 & 27.94 & 24.12\\
\addlinespace
\multicolumn{8}{@{}l}{\textit{Ten years apart, nine pairs}}\\
2025 & Next year & 35.4 & 14.87 & 4.86 & 9.76 & 5.56 & 4.99\\
2026 & Next year & 35.4 & 14.21 & 5.14 & 8.28 & 6.49 & 5.79\\
2025 & 2024 & 77.9 & 99.62 & 17.46 & 29.12 & 41.37 & 23.44\\
2026 & 2024 & 77.9 & 96.23 & 16.34 & 27.61 & 34.58 & 21.03\\
\bottomrule
\end{tabular*}

\smallskip
\begin{minipage}{\linewidth}
\footnotesize Area withheld is the median percentage of the area mapped in both years before exclusion. The same year pairs were compared in each row within an interval. Each pair received equal weight.
\end{minipage}
\end{table}

Applying 2024 coverage to the same 12 pairs withheld a median of 79.9\% of the reference area. The mean absolute error for matching increased to 18.77 and 18.76 percentage points, respectively. Carrying the initial values forward gave smaller mean errors of 12.45 and 12.95 points. The median errors, however, were smaller for matching (6.60 and 10.08 points) than for carrying values forward (9.83 and 12.69 points). Both methods gave the wrong direction in two pairs in the 2025 release and four in the 2026 release.

The comparison for 2010--2011 illustrates the effect of the locations omitted. In the 2026 release, mean incidence decreased by 3.25\% over the full reference area. In the subset still mapped in 2012, it increased by 4.30\%. Restricting the same comparison to the locations mapped in 2024 gave an increase of 82.05\%. The locations omitted under the latter restriction accounted for 52.2\% of the initial weighted sum, and their mean incidence decreased by 81.4\%.

For ten-year intervals, matching gave the smallest mean absolute error under both exclusions in both releases. The regression tree had a larger mean error than matching in each of the eight comparisons in Table~\ref{tab:masks}. Appendix~\ref{app:masking} gives the results for all eligible pairs and the sensitivity to individual year pairs.

\subsection{Provincial contributions to differences between releases}

On the 26,592~\km{} mapped throughout 2018--2024, mean incidence decreased by 36.7\% in the 2025 release and increased by 35.0\% in the 2026 release. Palawan accounted for 54.1\% of this area and 66.0 percentage points of the 71.7-point difference between releases (Table~\ref{tab:province}). In the earlier release, the decrease in Palawan more than offset the increases in the other provinces. In the later release, Palawan and Sultan Kudarat together contributed 31.5 percentage points to the increase.

\begin{table}[htbp]
\centering
\caption{Provincial contributions to the change in mean incidence on the area mapped throughout 2018--2024.}
\label{tab:province}
\small
\begin{tabular*}{\linewidth}{@{\extracolsep{\fill}}lrrrr@{}}
\toprule
& Area share & \multicolumn{3}{c}{Contribution (percentage points)}\\
\cmidrule(l){3-5}
Province & (\%) & August 2025 & August 2026 & Difference\\
\midrule
Davao del Norte & 12.16 & $+2.24$ & $+2.35$ & $+0.11$\\
Maguindanao & 16.57 & $+1.85$ & $+1.10$ & $-0.76$\\
Palawan & 54.11 & $-49.37$ & $+16.62$ & $+65.99$\\
Sultan Kudarat & 15.98 & $+8.39$ & $+14.93$ & $+6.53$\\
Other provinces & 1.18 & $+0.23$ & $+0.01$ & $-0.22$\\
\midrule
Total & 100.00 & $-36.66$ & $+35.01$ & $+71.67$\\
\bottomrule
\end{tabular*}

\smallskip
\begin{minipage}{\linewidth}
\footnotesize Differences were calculated from unrounded contributions by subtracting the earlier release from the later release. Each release uses its own overall mean in 2018 as the denominator.
\end{minipage}
\end{table}

The direction also depended on the initial year. From 2019 to 2024, mean incidence decreased by 48.3\% in the earlier release and 4.8\% in the later release. From 2020 to 2024, it decreased by 28.8\% in the earlier release and increased by 38.5\% in the later release. From 2022 to 2024, it increased by 31.2\% and 156.9\%, respectively. The cells mapped each year were identical throughout 2019--2024. The differences over these intervals therefore arose from the estimated values assigned to the same locations.

\FloatBarrier
\subsection{Annual changes in Palawan and reported malaria cases}

\begin{figure}[htbp]
\centering
\includegraphics[width=\linewidth]{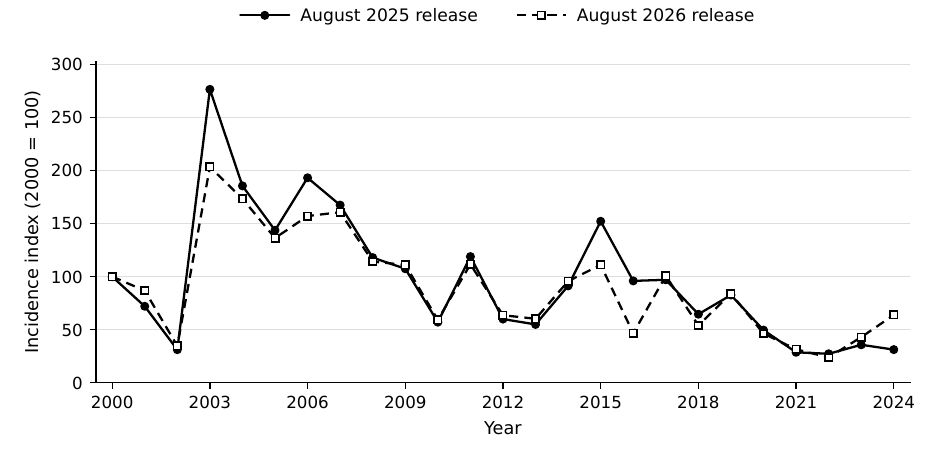}
\caption{Annual mean \pf{} incidence in 959 Palawan cells mapped every year. The 2024 indices were 31.2 in the 2025 release and 63.9 in the 2026 release (2000 = 100).}
\label{fig:palawan}
\end{figure}

Only 959 cells, all in Palawan, had an estimate in every year from 2000 to 2024. These cells covered 14,388~\km{}, or 99.0\% of the province. Mean incidence on this area decreased by 68.8\% in the 2025 release and 36.1\% in the 2026 release over the study period (Figure~\ref{fig:palawan}). Both releases showed a decrease in 77.5\% of the area.

From 2013 to 2014, both releases showed an increase across 97.3\% of the continuously mapped area in Palawan. During the same period, reported malaria cases in the three districts decreased by 21.2\%, and reported \pf{} cases nationwide decreased by 24.3\% (Table~\ref{tab:cases}). In 2015, the district count more than doubled, from 2,089 to 4,291, and both releases showed a further increase in mean incidence. The separate provincial listing gave higher counts in both years and a similar increase of 93.9\%, from 3,608 to 6,996 \citep{espino}.

\begin{table}[htbp]
\centering
\caption{Annual changes in mean incidence in Palawan and in reported case counts (\%).}
\label{tab:cases}
\small
\begin{tabular*}{\linewidth}{@{\extracolsep{\fill}}lrrrrr@{}}
\toprule
& \multicolumn{2}{c}{Palawan mean incidence} & Both maps & \multicolumn{2}{c}{Reported cases}\\
\cmidrule(lr){2-3}\cmidrule(l){5-6}
Interval & 2025 release & 2026 release & increased\textsuperscript{a} & Palawan\textsuperscript{b} & Philippines\textsuperscript{c}\\
\midrule
2013--2014 & $+66.1$ & $+58.8$ & 97.3 & $-21.2$ & $-24.3$\\
2014--2015 & $+66.7$ & $+16.1$ & 74.4 & $+105.4$ & $+26.8$\\
\addlinespace
2022--2023 & $+31.2$ & $+80.2$ & 91.4 & $+108.6$ & $+100.9$\\
2023--2024 & $-12.7$ & $+48.7$ & 36.0 & $+36.8$ & $+36.2$\\
\bottomrule
\end{tabular*}

\smallskip
\begin{minipage}{\linewidth}
\footnotesize \textsuperscript{a}Percentage of the continuously mapped area in Palawan where both releases showed an increase. \textsuperscript{b}All species in the three districts in 2013--2015 and in Palawan including Puerto Princesa City in 2022--2024 \citep{blanco,psa}. \textsuperscript{c}National \pf{} category excluding mixed infections \citep{who25,who26}.
\end{minipage}
\end{table}

From 2022 to 2023, mean incidence in Palawan increased by 31.2\% in the earlier release and 80.2\% in the later release. Both showed an increase across 91.4\% of the area. Reported cases in Palawan increased from 3,157 to 6,587, and reported \pf{} cases nationwide increased from 2,509 to 5,040. In 2024, the counts increased to 9,013 and 6,866, respectively. Mean incidence in Palawan decreased by 12.7\% in the earlier release and increased by 48.7\% in the later release. The direction differed between releases across 64.0\% of the area. Excluding Puerto Princesa City, the reported rate in Palawan increased from 321.0 per 100,000 population in 2022 to 659.6 in 2023 and 905.5 in 2024.

Nationally, the number of malaria examinations increased by 21.5\% in 2023 and 63.9\% in 2024. Confirmed cases per 100 examinations increased from 1.12 to 1.77 in 2023 and decreased to 1.56 in 2024. Both diagnostic methods detected more cases per 100 examinations in 2023. In 2024, the corresponding figure increased from 0.65 to 0.96 for microscopy and decreased from 2.40 to 2.00 for rapid diagnostic tests (Appendix~\ref{app:surveillance}).

\FloatBarrier
\section{Discussion}

\subsection{Interpretation of long-term changes in mapped incidence}

Mean \pf{} incidence decreased from 2000 to 2024 in the Philippine locations mapped at both dates. The decrease was evident in both releases, across alternative boundary assignments and over periods averaging several years at each endpoint. Its magnitude relative to the initial difference between locations explains why the two releases gave opposite conclusions when all available estimates were compared. In the 2026 release, even a reduction of more than half in the retained locations left their mean incidence two-thirds higher than the initial mean for the entire mapped area.

The choice of area reversed the direction of change in more than half of the comparisons at least ten years apart in each release. By comparison, 46 of the 48 consecutive-year comparisons across the two releases agreed in direction under both geographic definitions. Agreement over consecutive years can therefore coexist with a substantial discrepancy over a longer interval. For programmes assessing progress since a baseline year, comparing the first and last maps directly is particularly important when coverage has decreased over several years.

The three geographic comparisons have distinct applications. Matching the endpoints describes the change in places represented on both maps. Requiring an estimate in every year permits an annual series for a constant area. In the Philippines, this requirement retained almost all of Palawan and excluded every other province. The separately published MAP national series provides the appropriate geographical scale for a countrywide comparison. Its decrease was larger than the decrease on the shared area in both releases.

\subsection{Representation of locations omitted from later maps}

The proportion of land retained gives only part of the information needed to assess how well the retained locations represent the initial map. In the 2026 release, the 12.5\% of the original area still mapped in 2024 contributed 42.5\% of the initial area-weighted sum of incidence. The 37.9\% increase required in the omitted area to offset the decrease in the retained area provides a reference for evaluating further evidence. A smaller increase, no change or a decrease in the omitted area would each imply a decrease over the full initial area, provided a comparable incidence measure applied there.

The historical comparisons indicate when matching is informative about a wider area. Under the following year's coverage, the median share of the initial weighted sum withheld from the 12 consecutive pairs was only 1.4\% in the earlier release and 1.6\% in the later release, although 22.5\% of the area was withheld. The change in the remaining locations consequently approximated the change over the reference area in most pairs. Applying 2024 coverage altered both the extent and the location of the exclusions. In 2010--2011, the locations excluded by applying 2024 coverage accounted for more than half of the initial weighted sum in the 2026 release. The decrease in these locations more than offset the increase in the remaining locations.

For consecutive years, carrying initial values forward reduced the mean error under 2024 coverage while increasing the median error. This procedure reduces the magnitude of the estimated change without altering its sign (Appendix~\ref{app:masking}). It reduced the effect of some large discrepancies but could not correct a reversal. For ten-year changes, matching was more accurate on average than carrying values forward, fitting a linear regression or fitting a regression tree. Neither regression model improved consistently on matching when cell incidence at baseline was the only predictor.

These results support reporting the area retained, lost and added, the initial means in the retained and omitted locations, and the change on the common area. When the final map is contained in the initial map, the two thresholds in equations~\eqref{eq:threshold} and~\eqref{eq:omitted} distinguish an observed change in the geographic composition of the maps from the change that would be required outside the final map to alter the conclusion for the original area.

\subsection{Changes in Palawan and their implications for surveillance}

The difference between releases from 2018 to 2024 arose mainly in Palawan. The two releases agreed on an increase from 2022 to 2024 in Palawan, but only the 2026 release indicated a further increase after 2023. Specifying both the baseline year and the release is therefore necessary even when the same locations are compared.

Among the recent annual changes in Palawan, the increase in 2023 was the most consistent across sources. Mean incidence increased in both releases, and the increase extended across more than nine-tenths of the continuously mapped area. Reported cases in Palawan more than doubled, as did the national \pf{} count. Both diagnostic methods detected more cases per 100 examinations nationally. In 2024, the national number of examinations increased faster than the number of confirmed cases, and the two diagnostic methods differed in the direction of change in cases detected per 100 examinations. The evidence of a further increase in incidence in 2024 was consequently less consistent across sources.

The maps and case reports placed the earlier increase in different years. Both releases indicated a widespread increase in 2014, when the district counts and the national \pf{} count decreased. In 2015, all four series increased. The two provincial sources indicated that cases approximately doubled in 2015 despite the difference in their totals.

Although four provinces retained extensive map coverage, only Palawan was identified as having active transmission in 2024 \citep{fund}. Even within Palawan, ascertainment depends on who is examined and which diagnostic method is used. Extending screening beyond febrile patients and using molecular diagnostics identified 313 additional infections in a health facility survey \citep{reyes}. In Rizal, Palawan, the sensitivity of routine diagnostics was lower in forested areas~\citep{fornace}. Annual counts by species, testing method and locality would help determine whether the geographic distribution of reported cases changed with the distribution of testing.

\subsection{Scope of the geographic and surveillance comparisons}

The mapped changes describe published estimates. The gridded files do not identify the reason for each omitted value. Treating point-service zeros as observed absence of infection would have assigned a disease status to 69,194 location-years without a raster estimate. The historical exclusions permit assessment against known estimates on earlier maps. Their results depend on the periods and geographic exclusions examined and do not establish the incidence in genuinely unmapped locations.

The national and local reporting series differ in their geographic coverage and case definitions. Routine surveillance also contributes to MAP estimates \citep{weiss2025}. Independent validation of the Palawan series would require province-wide observations by species and confirmation that the observations were excluded from the estimation of both releases. The present comparison establishes when the directions of change agree and where the timing differs. Reporting the geographic denominators, release identifiers and processing decisions permits these comparisons to be reproduced and reassessed as estimates are revised \citep{gather}.

\section{Conclusions}

Modelled \pf{} incidence decreased between 2000 and 2024 in Philippine locations mapped at both dates. The locations retained in 2024 had substantially higher initial incidence than those omitted. In the August 2026 release, this difference was sufficient for a 51.2\% decrease in the retained locations to coincide with a 66.5\% increase across the areas mapped in each year. Matching locations gave the smallest mean absolute error for ten-year changes in the historical comparisons. For long-term assessments, the change on the shared area should be reported together with the proportion of the original area retained and the initial incidence in retained and omitted locations. In Palawan, the most consistent recent increase occurred in 2023.

\section*{Declarations and acknowledgements}
\begingroup
\small
\setlength{\parskip}{3pt}
\setlength{\parindent}{0pt}

\textbf{Data and code availability.} The MAP data platform provides the annual incidence grids and national series for releases 202508 and 202608 \citep{map25,map26}. Administrative boundaries are available from GADM \citep{gadm}. The aggregate surveillance sources are identified in Appendix~\ref{app:surveillance}. The replication files prepared for this study contain derived cell areas, incidence indices, coverage masks and Python scripts for the geographic comparisons, surveillance checks and figures. No individual health records were used.

\textbf{Funding.} This research did not receive any specific grant from funding agencies in the public, commercial or not-for-profit sectors.

\textbf{Declaration of competing interest.} Neither author has a competing interest to declare.

\textbf{Use of AI-assisted technologies.} OpenAI Codex assisted with literature searches, debugging and verification of Python scripts, and for a coherence and grammar review of the manuscript. No generative AI was used in the creation of any of the figures in this manuscript.

\textbf{Acknowledgements.} The authors thank the Malaria Atlas Project and the contributors to GADM for making the data available.
\endgroup

\clearpage
\appendix
\section{Decomposition of a change in the mapped mean}
\label{app:decomposition}

For any two maps with a nonempty shared area and positive initial means, adding and subtracting the two means on the shared area gives
\begin{align}
d_{\mathrm{all}}=\frac{100}{\mu_s(A)}\Big[&
\underbrace{\mu_s(R)-\mu_s(A)}_{\text{initial composition}}
+\underbrace{\mu_t(R)-\mu_s(R)}_{\text{change on the shared area}}
+\underbrace{\mu_t(B)-\mu_t(R)}_{\text{final composition}}\Big].
\label{eq:identity}
\end{align}
All three terms are expressed relative to the same initial mean. The middle term, including the common multiplier, equals $k\,d_R$. If $A=B$, both composition terms vanish. If $B=R$, the final composition term vanishes and equation~\eqref{eq:threshold} follows. In this nested case, the directions coincide when $k=1$. For $0<k<1$, an increase on $R$ gives a decrease across the two maps precisely when $0<d_R<d_R^{*}$. In the 2026 release, the initial composition contributed $+241.16$ percentage points and the change on the shared area contributed $-174.63$ points from 2000 to 2024. Their sum before rounding was $+66.52$ points. The corresponding contributions in the 2025 release were $+276.60$ and $-291.75$ points. This decomposition compares two published means and requires no estimate outside either map.

\section{Sensitivity to the years and boundary assignment}
\label{app:windows}

The common area was defined separately for each pair of windows. The first three years were 2000--2002 and the last three were 2022--2024. The five-year windows were 2000--2004 and 2020--2024. The area common to all years in each pair of windows was 26,592~\km{} with fractional assignment and 26,998~\km{} with assignment by cell centre. Mean incidence decreased on the common area in all 12 comparisons (Table~\ref{tab:windows}).

\begin{table}[htbp]
\centering
\caption{Percentage change in mean incidence between the first and last windows of 2000--2024.}
\label{tab:windows}
\small
\begin{tabular*}{\linewidth}{@{\extracolsep{\fill}}lcrrrr@{}}
\toprule
& Years per & \multicolumn{2}{c}{August 2025} & \multicolumn{2}{c}{August 2026}\\
\cmidrule(lr){3-4}\cmidrule(l){5-6}
Cell assignment & window & All available & Common & All available & Common\\
\midrule
Fractional & 1 & $-15.2$ & $-77.5$ & $+66.5$ & $-51.2$\\
& 3 & $+3.6$ & $-70.6$ & $+45.3$ & $-54.2$\\
& 5 & $-9.7$ & $-77.3$ & $+23.6$ & $-67.1$\\
\addlinespace
Cell centre & 1 & $-14.0$ & $-76.8$ & $+69.0$ & $-49.7$\\
& 3 & $+5.2$ & $-69.7$ & $+47.6$ & $-52.7$\\
& 5 & $-8.7$ & $-76.8$ & $+25.1$ & $-66.2$\\
\bottomrule
\end{tabular*}
\end{table}

\section{Errors in representing a larger area by the remaining cells}
\label{app:masking}

Let $V$ and $H$ be the remaining and withheld portions of a reference area $R$, with positive initial weighted sums. Let $q$ be the share of the initial weighted sum attributable to $H$. The reference change is $d_R=(1-q)d_V+q\,d_H$. Matching the remaining locations gives $\widehat d_{\rm match}=d_V$. Carrying the initial values forward sets the estimated change on $H$ to zero and gives $\widehat d_{\rm carry}=(1-q)d_V$. Subtracting the reference change gives
\begin{equation}
\widehat d_{\rm match}-d_R=q(d_V-d_H),
\qquad
\widehat d_{\rm carry}-d_R=-q\,d_H.
\label{eq:errors}
\end{equation}
Since $0<q<1$, the two estimates have the same sign and are both zero when $d_V=0$. The estimate from matching also results from applying the proportional change in the remaining cells to the withheld cells. It equals the reference change precisely when $d_V=d_H$. If no area is withheld, both procedures recover the reference change. If no area remains, the comparison is undefined.

Of 23 consecutive and 14 ten-year pairs ending by 2023, the following year's coverage excluded some cells in 12 and nine pairs, respectively. The corresponding numbers for 2024 coverage were 18 and nine. All other exclusions left the entire reference area visible. The pairs eligible under both rules comprised 2001--2002 and the 11 consecutive pairs from 2007 to 2018, together with the nine ten-year pairs starting in 2000 through 2008. The same pairs were eligible in both releases.

Across all 18 consecutive pairs eligible under 2024 coverage, the mean absolute errors for matching were 25.42 and 25.05 percentage points in the earlier and later releases, respectively. The corresponding errors for carrying values forward were 11.55 and 11.04 points. When the analysis was restricted to pairs with at least 10\% of the reference area withheld, the mean errors for matching were 2.43 and 3.54 points under the following year's coverage (seven pairs) and 26.91 and 26.52 points under 2024 coverage (17 pairs).

For the 12 consecutive pairs eligible under both rules, the mean absolute error for matching was recalculated after omitting each pair in turn. Under the following year's coverage, the largest of these means was 1.66 points in the 2025 release and 2.47 points in the 2026 release. Under 2024 coverage, even the smallest means were 11.67 and 12.71 points, respectively.

\section{Surveillance series and case definitions}
\label{app:surveillance}

The Palawan totals for 2013--2015 in Table~\ref{tab:counts} were obtained by adding the three district entries in \citet{blanco}. The 2022--2024 counts combine the respective Palawan totals of 3,096, 6,370 and 8,898 with 61, 217 and 115 cases reported for Puerto Princesa City \citep{psa}. Provincial and city rates were not added. The 2015 and 2022 values belong to separate reporting series.

\begin{table}[htbp]
\centering
\caption{Reported cases in Palawan and national case counts and examinations in the Philippines.}
\label{tab:counts}
\small
\begin{tabular*}{\linewidth}{@{\extracolsep{\fill}}lrrrrrrr@{}}
\toprule
& Palawan & \multicolumn{3}{c}{National counts} & \multicolumn{3}{c}{Confirmed per 100 exams}\\
\cmidrule(lr){3-5}\cmidrule(l){6-8}
Year & All species & \pf & All species & Exams & Both & Microscopy & Rapid test\\
\midrule
2013 & 2,651 & 4,968 & 7,720 & 352,617 & 2.19 & 1.84 & 5.37\\
2014 & 2,089 & 3,760 & 6,087 & 339,307 & 1.79 & 1.26 & 4.79\\
2015 & 4,291 & 4,769 & 11,410 & 314,975 & 3.62 & 2.53 & 6.34\\
\addlinespace
2022 & 3,157 & 2,509 & 3,245 & 290,324 & 1.12 & 0.41 & 1.46\\
2023 & 6,587 & 5,040 & 6,248 & 352,760 & 1.77 & 0.65 & 2.40\\
2024 & 9,013 & 6,866 & 9,021 & 578,191 & 1.56 & 0.96 & 2.00\\
\bottomrule
\end{tabular*}
\end{table}

The 2025 and 2026 World Health Organization (WHO) reports agreed on the six annual values for each of seven indicators, namely the \pf{} count, mixed infections, all confirmed cases, and the numbers examined and positive by each diagnostic method \citep{who25,who26}. Species counts follow the WHO classification of indigenous cases, with adjustments depending on the information available each year. The all-species national counts cover all confirmed cases. In 2015, Annex~4K included 5,519 cases of unknown species. In 2023, it gave a residual of $-1$ for that category. Neither entry was allocated to a species. National reporting completeness decreased from 100\% in 2023 to 90.5\% in 2024 in Annex~4J.

In 2023, the published Palawan total of 6,587 exceeded the national confirmed total of 6,248. The available tables do not resolve this discrepancy. Each change was therefore calculated within its own series. Neither the proportion of national cases attributable to Palawan nor the provincial species distribution was estimated from these totals.

\clearpage
\bibliographystyle{unsrtnat}
\bibliography{references}
\end{document}